\documentclass[aps,prl,10pt,twocolumn,superscriptaddress,floatfix,%
               nofootinbib]{revtex4-2}

\usepackage{amsmath,amssymb}
\usepackage{graphicx}
\usepackage{bm,booktabs,braket}
\usepackage{tikz,xcolor}

\begin{document}

\title{Plasmons without a Drude weight in magic-angle twisted bilayer graphene}

\author{Miguel S\'anchez S\'anchez}
\affiliation{Instituto de Ciencia de Materiales de Madrid (ICMM), CSIC,
             E-28049 Madrid, Spain}

\author{Igor Vasilevskiy}
\affiliation{Quantum Advanced Research Center (QuARC), CSIC,
             E-28049 Madrid, Spain}
\affiliation{Instituto de Ciencia de Materiales de Madrid (ICMM), CSIC,
             E-28049 Madrid, Spain}

\author{Suheng Xu}
\affiliation{Department of Physics, Columbia University, New York, New York 10027, USA}

\author{Jos\'e Gonz\'alez}
\affiliation{Instituto de Estructura de la Materia (IEM), CSIC,
             E-28006 Madrid, Spain}

\author{Dmitri N. Basov}
\affiliation{Department of Physics, Columbia University, New York, New York 10027, USA}

\author{Tobias Stauber}
\email{tobias.stauber@csic.es}
\affiliation{Quantum Advanced Research Center (QuARC), CSIC,
             E-28049 Madrid, Spain}
\affiliation{Instituto de Ciencia de Materiales de Madrid (ICMM), CSIC,
             E-28049 Madrid, Spain}

\date{December 15, 2026}

\begin{abstract}
At charge neutrality and zero temperature, twisted bilayer graphene has no Fermi-surface Drude
weight, yet its interband response can sustain dispersing loss resonances.
We relate this response to the downward zeros of the reactive spectral
weight $\chi(\omega)=\omega\,\mathrm{Im}\,\sigma(\omega)$.
Near a zero, its position and slope give a simple approximation to the collective branch. Furthermore, two moments of the absorption estimate the first zero
to about $10\%$ across six optical datasets spanning a factor of eight in
energy. The moments admit a parallel LC interpretation, with inductive and
capacitive contributions tied to energy-weighted interband quantum
geometry, however, nontrivial topology is not required. For the
symmetry-broken states studied at filling $\nu=-2$ under pressure, the calculation
gives a narrow interband resonance in the intervalley-coherent
state and a broad response in the valley-polarized state.
\end{abstract}
\maketitle

\emph{Introduction.}---In a metal, the Drude weight and Coulomb interaction
determine the long-wavelength plasmon dispersion. Neutral twisted bilayer
graphene (TBG) has no Fermi-surface Drude weight, but interband transitions
still give a finite optical response and its frequency dependence provides
a route to the collective dispersion \cite{Stauber2016,Hesp2021}. The relevant information is therefore not only the carrier density or the density of states, but the distribution of optical weight and the reactive response that accompanies it.

Graphene provides a useful starting point for this distinction as infrared
spectroscopy established the transfer of weight between interband absorption
and the intraband sector as the chemical potential is varied~\cite{Li2008,Basov2014}.
Near-field nanoscopy then resolved the plasmonic response and its gate-dependent
propagation~\cite{Fei2011,Fei2012,Chen2012}. Encapsulation and cryogenic imaging
showed how the electronic response and losses in the surrounding dielectrics
jointly determine plasmon damping~\cite{Woessner2015,Ni2018} and optical pumping
also allows the plasmon response to be switched on ultrafast time
scales~\cite{Ni2016}. Doped monolayer and bilayer graphene further provide a reference for interaction-renormalized plasmons governed by intraband optical weight~\cite{Abedinpour2011,Stauber2017} and terahertz spacetime measurements can now connect their propagation directly
to the Drude response~\cite{Xu2026}. These measurements make optical spectral weight and its collective redistribution experimentally accessible quantities.

In TBG, the narrow moir\'e bands~\cite{Bistritzer2011} that support correlated
insulating and superconducting states~\cite{Cao2018correlated,Cao2018superconductivity}
are accompanied by nearby remote bands. Their transitions give structured
absorption~\cite{Moon13,Stauber2013,Catarina19}, quasi-flat plasmonic
bands~\cite{Stauber2016,Novelli2020,Palamara2026}, and windows for weakly damped
modes~\cite{Lewandowski2019,Khaliji20,Papaj2020,StauberSmallScience2023}. Exchange with the remote
bands can change the bandwidths and optical matrix elements substantially,
so the interacting reference bands matter~\cite{SanchezSanchez2025,SanchezSanchezStauber2026,SanchezSanchezRenorm2025}.
Self-consistent charge inhomogeneity and interlayer tunneling likewise affect
the optical and plasmon spectra~\cite{Novelli2020}.

Experiments have imaged moir\'e-controlled nano-light propagation~\cite{Sunku2018},
interband collective excitations near the magic angle~\cite{Hesp2021}, and
chiral and slow plasmons in twisted graphene~\cite{Huang2022}. Plasmonic
polarization sensing further resolves electrostatic superlattice
potentials~\cite{Zhang2025PRX}. Related plasmon morphing in graphene
superlattices~\cite{Tomadin2014} illustrates how minibands redistribute
collective weight. Let us also mention that optical matrix elements depend on the geometry of the Bloch wave functions~\cite{Topp2021,Chen2025}, i.e., a large joint density of states
alone does not fix the strength or lifetime of the resulting loss feature.

In this Letter, we show that a downward zero of $\chi=\omega\,\mathrm{Im}\,\sigma$ bounds a branch in the loss function, described locally by the downward zero, $\bar\omega$, and its slope, $\bar\sigma$. For spectrally separated absorption bands, two moments estimate these two quantities which can be traced back to the Kramers-Kronig relation that connects absorption to the collective response. We test neutral and doped TBG and two competing insulating states for different Coulomb kernels. The companion paper~\cite{CompanionPRB} develops the broader microscopic response using common optical input and selected spectra.

\begin{figure*}[tp]\centering
 \includegraphics[width=0.99\textwidth]{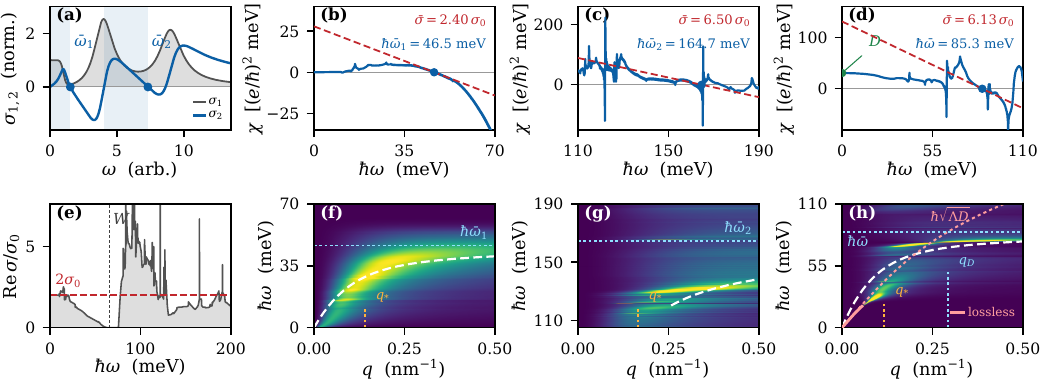}
\caption{
Optical conductivity and loss function for $\theta=1.08^\circ$, $\epsilon=10$, and double-gate geometry with $\xi=10$~nm. (a) Schematic absorption and reactive response where shading marks $\sigma_2>0$. (e) $\sigma_1(\omega)$ in units of $\sigma_0=e^2/(4\hbar)$ at $\mu=0$. (b),(c) Reactive spectral weight $\chi$ with linear fits (red).
(f),(g) Loss maps with Eq.~\eqref{eq:branch} (white dashed) and $\hbar\bar\omega$ (dotted). (d),(h) The same construction at $\mu\simeq150$~meV, including the Drude curve $\omega_D=\sqrt{\Lambda(q)D}$ (pink dotted)
with $D=30.6(e/\hbar)^2$~meV. The solid pink segment in (h) marks the lossless plasmon below the absorption onset within the collisionless response. Orange ticks mark $\Lambda(q_*)\bar\sigma=\bar\omega$ in (f)--(h); the blue tick in (h) marks $\Lambda(q_D)D=\bar\omega^2$.}
 \label{fig:main}
\end{figure*}

\emph{Reactive spectral weight.}---We use the physical sheet
conductivity $\sigma=\sigma_1+i\sigma_2$ and define
$\chi(\omega)=\omega\sigma_2(\omega)$. Its zero-frequency limit is the
Drude weight $D=\lim_{\omega\to0}\omega\sigma_2(\omega)$, so that
$\sigma_1=\pi D\delta(\omega)+\sigma_1^{\rm reg}$. For a sheet midway between two metallic gates, the dielectric function in the local random-phase approximation (RPA) then reads
\begin{equation}
 \varepsilon(q,\omega)=1+i\frac{\Lambda(q)}{\omega}\sigma(\omega)\;,
 \label{eq:dielectric}
\end{equation}
with $\Lambda(q)=\frac{qG(q)}{2\varepsilon_0\epsilon_{\rm RPA}}$, $G(q)=\tanh(q\xi/2)$, $\epsilon_{\rm RPA}$ is the background relative dielectric constant, and $\xi=10$~nm is the gate-to-gate separation. The ungated limit has $G=1$. The local approximation requires $q$ well below the moir\'e reciprocal-lattice scale, $|\bm G_M|\simeq0.73$~nm$^{-1}$ at $1.41^\circ$ and $|\bm G_M|\simeq0.56$~nm$^{-1}$ at $1.08^\circ$. For the scalar spectra we use the in-plane average $\sigma=(\sigma_{xx}+\sigma_{yy})/2$; a directional response instead uses $\sigma_L=\hat q_i\sigma_{ij}\hat q_j$. The real-frequency condition $\mathrm{Re}\,\varepsilon=0$ becomes
\begin{equation}
 \omega_p^2=\Lambda(q)\chi(\omega_p)\;,\label{eq:plasmon}
\end{equation}
for which $\sigma_2>0$ is needed. A sharp mode additionally requires sufficiently small $\sigma_1$.

We calculate the optical input from self-consistent tight-binding
Hartree-Fock bands~\cite{Moon13,SanchezSanchezStauber2026}, using the Kubo
formula for $\sigma_1$ and the Kramers-Kronig relation for $\sigma_2$.
The symmetric mean-field solutions are obtained for twist-angles  $\theta=1.41^\circ$ and $1.08^\circ$ and Hartree-Fock dielectric constants $\epsilon_{\rm HF}=\infty,10,5$. The corresponding RPA kernels use $\epsilon_{\rm RPA}=50,10,5$, with $\epsilon_{\rm RPA}=50$ serving as a finite weak-interaction reference for the bare optical input. We mostly suppress the subscripts and the bare dataset is labeled $\epsilon=50$ in the moment and loss plots. The Supplemental Material gives the model parameters, optical-response conventions, moment tests, quantum-geometric relations, and the corresponding spectra at $1.41^\circ$ for comparison with Fig.~\ref{fig:main}~\cite{SM}.

In graphene,
both self-energy and vertex corrections enter the optical conductivity when calculated perturbatively \cite{Herbut2008,Mishchenko2008,Sheehy2009,Juricic2010,SodemannFogler2012,Rosenstein2013,TeberKotikov2014,Link2016}.
The resulting change in absorption can be modest even when the band
velocity is strongly renormalized~\cite{Boyda2016,Stauber2017}. Our input is
the independent-particle response of the self-consistent Hartree-Fock
Hamiltonian. Eq.~\eqref{eq:dielectric} then summarizes the longitudinal response to an external electric field. The companion paper compares
the (gated and ungated) response in more detail~\cite{CompanionPRB}.
The chemical-potential sweeps change occupations of the reference bands without repeating Hartree--Fock self-consistency. We expect these calculations to capture the qualitative evolution, but quantitative predictions would require a self-consistent treatment of doping-induced changes in the bands, order parameters, and phase stability.

\emph{A bounded branch.}---At neutrality, the collective dispersion is
controlled by the frequency dependence of the interband response. Let us now consider an interval in which $\chi$ is positive and decreases towards a
zero, see Fig.~\ref{fig:main}(a). With increasing wave vector, $\Lambda(q)$ grows and the mode can
satisfy Eq.~\eqref{eq:plasmon} closer to this zero. The branch thus approaches
an upper energy set by the optical spectrum. To describe this approach,
we expand $\chi$ around the zero and retain its local slope,
\begin{equation}
 \chi(\omega)\simeq\bar\sigma(\bar\omega-\omega)\;,\;
 \bar\sigma=-\left.\frac{d\chi}{d\omega}\right|_{\bar\omega}>0\;.
 \label{eq:lin}
\end{equation}
Substitution in Eq.~\eqref{eq:plasmon} gives
\begin{equation}
 \omega_p(q)=\frac{\sqrt{u^2+4u\bar\omega}-u}{2},\;
 u=\Lambda(q)\bar\sigma.
 \label{eq:branch}
\end{equation}
In the formal large-$q$ continuation of this local approximation, $\omega_p$ approaches $\bar\omega$ from below. A positive interval of $\chi$ alone does not ensure a dielectric zero at a specified $q$. 

For the neutral example at $\theta=1.08^\circ$ and $\epsilon=10$,
the linear fits near the downward zeros of $\chi$ have intercepts
$\hbar\bar\omega_1=46.5$~meV and $\hbar\bar\omega_2=164.7$~meV,
see Figs.~\ref{fig:main}(b), (c), and give the branch approximations
shown in Figs.~\ref{fig:main}(f), (g).
The first zero lies within the reduced low-energy absorption plateau
and the second follows the flat-to-remote-band absorption.
We define a crossover scale $q_*$ by
$\Lambda(q_*)\bar\sigma=\bar\omega$, yielding
$q_*=0.14$~nm$^{-1}$ for the first branch.
The full response satisfies $\mathrm{Re}\,\varepsilon=0$ near
$\hbar\omega=24$~meV at $q=0.20$~nm$^{-1}$ for the first branch
and $131$~meV at $q=0.30$~nm$^{-1}$ for the higher branch. At $1.41^\circ$ and $q=0.4$~nm$^{-1}$, only the higher branch
exhibits a $\mathrm{Re}\,\varepsilon=0$ crossing, near $202$~meV~\cite{SM}.

Eq.~\eqref{eq:branch} applies near the finite-frequency zero, $\bar\omega$. Its
intercept $\chi_0=\bar\sigma\bar\omega$, however, is not the true Drude weight and extrapolation to $q\to0$ would incorrectly imply an acoustic neutral mode.

\emph{Loss function.}---We describe the collective response through the loss function
\begin{equation*}
 S(q,\omega)=-\mathrm{Im}\,\frac{1}{\varepsilon(q,\omega)}
 =\frac{\varepsilon_2(q,\omega)}{|\varepsilon(q,\omega)|^2}\;,
\end{equation*}
where $\varepsilon=\varepsilon_1+i\varepsilon_2$. For a dielectric zero within the linearization window, the local slope determines the mode residue and, at weak damping, its linewidth. In the lossless limit, the mode contribution is $S(q,\omega)=\frac{\pi}{2}\omega_pZ(q)\delta(\omega-\omega_p)$, with
\begin{equation}
 Z(q)=\frac{2(\bar\omega-\omega_p)}{2\bar\omega-\omega_p}\;.
 \label{eq:weight}
\end{equation}
For weak damping and slowly varying absorption, its full width at half
maximum (FWHM) gives
\begin{equation}
 Q=\frac{\omega_p}{\Delta\omega_p}
 \simeq\frac{\bar\sigma(2\bar\omega-\omega_p)}{2\omega_p\sigma_1(\omega_p)}\;,
 \label{eq:Q}
\end{equation}
with $\Delta\omega_p=
 \frac{2\varepsilon_2(q,\omega_p)}{|\partial_\omega\varepsilon_1(q,\omega_p)|}$.
The reactive slope and absorption thus determine the mode quality factor. For neutral TBG at $\theta=1.08^\circ$ and $\epsilon=10$, the low-energy loss peak is broad, with $Q_{\rm peak}\simeq1.6$ at $q=0.2$~nm$^{-1}$, and the weak-damping estimate in Eq.~\eqref{eq:Q} is therefore not controlled for this peak.

\begin{figure}[!t]\centering
 \includegraphics[width=\columnwidth]{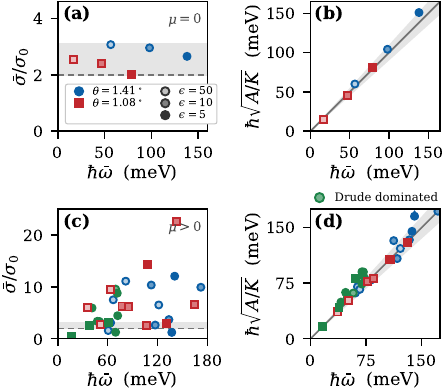}
 \caption{Moment analysis for symmetric TBG. Circles and squares denote
 $\theta=1.41^\circ$ and $1.08^\circ$; increasing shade denotes
 $\epsilon=50,10,5$. (a),(b) Neutral slopes and static estimates of the
 first downward zero. (c),(d) First retained downward zero at finite
 doping. Blue ($1.41^\circ$) and red
 ($1.08^\circ$) symbols use separated interband absorption blocks;
 green symbols use a Pauli-blocked window dominated by Drude weight,
 with the shape still identifying the angle. Panels (c) and (d) contain 32 and 29 selected cases, respectively; several points overlap. Three cases fail
 $K(\bar\omega)\ge K(0)$ and are omitted from (d). For the interband
 cases, (d) uses $K(\bar\omega)$ at the known zero, as discussed in the
 text. Grey bands in (b),(d): $\pm10\%$.}
 \label{fig:sumrule}
\end{figure}

\emph{Two absorption moments.}---Eq.~\eqref{eq:lin} uses a zero
and slope determined from the full reactive response. We now
consider a second approach: for the neutral symmetric spectra, we estimate these quantities from the absorption without first locating the zero. At neutrality, the exact
zero condition is
\begin{equation}
 \mathcal P\int_0^\infty\frac{\sigma_1(\omega')\,d\omega'}{\bar\omega^2-\omega'^2}=0\;.
 \label{eq:balance}
\end{equation}
Absorption below and above the zero contributes with opposite signs. We can now choose a spectral minimum of energy $W$ separating a low-energy block
from remote absorption. The low-energy optical weight $A$ and the upper-band
moment $K$ are
\begin{equation}
 A=\int_0^{W/\hbar}\sigma_1(\omega')\,d\omega'\;,\;
 K=\int_{W/\hbar}^\infty\frac{\sigma_1(\omega')}{\omega'^2}\,d\omega'\;.
 \label{eq:twomoment}
\end{equation}
The quantity $2K/\pi$ is the static sheet polarizability contributed by
these higher-energy transitions~\cite{Komissarov2024}.
For the neutral spectrum in Fig.~\ref{fig:main}(e), the minimum at
$W=65.9$~meV separates the reduced low-energy plateau from the
flat-to-remote-band absorption. We can now write the response in the quadratic moment approximation
\begin{equation}
 \chi_{\rm mom}(\omega)=\frac{2}{\pi}(A-K\omega^2)\;.
 \label{eq:quadraticmoment}
\end{equation}
This parabola approximates the exact Kramers-Kronig integral using a separation
of spectral scales, see SM. It is distinct from the local linear expansion of
Eq.~\eqref{eq:lin} and its own zero and slope are
\begin{equation}
 \bar\omega_{\rm mom}=\sqrt{A/K}\;,\;
 \bar\sigma_{\rm mom}=\frac4\pi\sqrt{AK}\;.
 \label{eq:sumrule}
\end{equation}
Equivalently, $\sigma_2\simeq1/(\omega L)-\omega C$, with
$L=\pi/(2A)$ and $C=2K/\pi$: the reactive response of a parallel
LC circuit. At $\bar\omega_{\rm mom}=1/\sqrt{LC}$, the inductive and
capacitive currents cancel. Low-energy interband transitions can supply
the inductive weight even when $D=0$. Both circuit parameters contain
energy-weighted quantum-metric contributions~\cite{Komissarov2024,VermaQueiroz2025}.
Where a mode exists, the Coulomb kernel determines its finite-$q$
approach to this optical zero, as discussed in the SM~\cite{SM}.

Eqs. (\ref{eq:sumrule}) provide estimates of $\bar\omega$ and $\bar\sigma$. The kernel
expansion is controlled  when the lower and upper absorption lie well
below and above the candidate zero, respectively. For the first neutral zero this condition is only partly met, since the low-energy plateau extends above $\bar\omega$ ($W=65.9$~meV versus $\hbar\bar\omega=46.5$~meV in Fig.~\ref{fig:main}(e)). The accuracy reported below is therefore an empirical finding rather than a controlled bound. 

Let us now test the quadratic moment approximation. Across the six datasets, $\hbar\bar\omega$ changes from about $16$ to $138$~meV, with moment estimates accurate to about $10\%$, see Fig.~\ref{fig:sumrule}(b). The slopes vary much less, $\bar\sigma=2.0$--$3.1\sigma_0$ where $\sigma_0=e^2/(4\hbar)$, see Fig.~\ref{fig:sumrule}(a), i.e., the increase of $A$ and decrease of $K$ reinforce one another in $A/K$ and partly compensate in $AK$. This limited variation is consistent with the Dirac-plateau scale $2\sigma_0$ of a graphene bilayer. At finite doping, the slopes are much more widely scattered, whereas many of the moment-based estimates remain close to the
numerical zero energies. The zero reflects a balance of integrated
optical weight, while its slope is more sensitive to nearby
absorption features. 

The loss spectra in this Letter use the double-gated geometry. At fixed optical input, changing $G(q)$ leaves $\bar\omega$ and $\bar\sigma$ unchanged, but changes the dispersion at fixed $q$. Changing the screening in the Hartree-Fock calculation, however, changes the bands, matrix elements, and thus also $\bar\omega$.

\begin{figure*}[tp]\centering
 \includegraphics[width=0.99\textwidth]{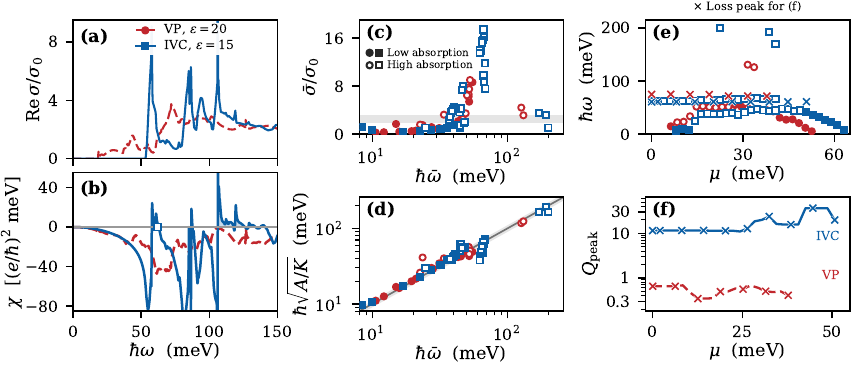}
 \caption{VP (red circles, $\epsilon=20$) and IVC (blue squares,
 $\epsilon=15$) at $\nu=-2$ under pressure. (a),(b) Optical input at
 $\mu=0$; absorption onsets $18.5$ and $53.3$~meV. Shading: $\chi>0$. In (b), the
 open blue square marks the IVC zero at $\hbar\bar\omega\simeq63$~meV,
 with $\bar\sigma=13.5\sigma_0$; VP has $\chi<0$ in this low-energy
 interval. (c),(d) Circles and squares show 81 retained optical zeros 
 for $\hbar\omega\lesssim250$~meV. In (c)--(e), filled symbols denote low absorption immediately below
 the zero; open symbols denote higher absorption, as defined in the
 supplemental material~\cite{SM}. (c) Slopes; shaded range: neutral
 symmetric states. (d) Static moment estimates: median absolute error
 $8.6\%$; $46/81$ cases within $\pm10\%$. (e) Optical-zero energies
 versus $\mu$. Crosses additionally mark the selected gated loss-peak
 energies at $q=0.2$~nm$^{-1}$, using the same state colors.
 (f) Peak sharpness $Q_{\rm peak}=\omega_{\rm peak}/\Delta\omega_{\rm FWHM}$
 on a log scale; matching crosses in (e),(f) refer to the same loss peaks
 at the same $\mu$.}
 \label{fig:sb}
\end{figure*}

\emph{Shell structure and quantum geometry.}---The prominence of
interband features in TBG follows from the moir\'e reconstruction of its
spectrum. Narrow bands and nearby groups of remote bands form a shell
structure that concentrates many transitions into restricted energy
ranges~\cite{Stauber2013}. When these transitions carry
appreciable optical weight, they produce a strongly reactive
response that can support interband plasmons~\cite{Stauber2016,Hesp2021}. Gaps or minima in absorption can then provide windows of reduced
damping~\cite{StauberSmallScience2023}.

The shell structure specifies the available transition energies. Their
optical strength also depends on how the Bloch wave functions vary with
momentum, which is the information contained in quantum geometry. 
Let $|u_{\bm k,n}\rangle$ be the
normalized cell-periodic Bloch state of a nondegenerate band $n$ at
wavevector $\bm k$ with energy $\epsilon_{\bm k,n}$. The longitudinal
quantum metric is the real part of the quantum geometric
tensor~\cite{Provost1980} and can be written as $g^n_{ii}(\bm k)=\sum_{m\ne n}|r^i_{nm}(\bm k)|^2$, with $r^i_{nm}(\bm k)=i\langle u_{\bm k,n}|\partial_{k_i}u_{\bm k,m}\rangle$, where $i=x,y$ denotes the field direction. It gives the summed dipole strength from band $n$ at wavevector $\bm k$~\cite{Chen2025}. The corresponding physical velocity matrix element obeys $|v^i_{nm}(\bm k)|^2=
 \frac{(\epsilon_{\bm k,m}-\epsilon_{\bm k,n})^2}{\hbar^2}
 |r^i_{nm}(\bm k)|^2$. These couplings can remain finite even when the intraband velocity is small~\cite{Topp2021}. Thus narrow bands can concentrate transitions
without suppressing their coupling to an electric field. 

For insulators, integrated optical sums relate to ground-state
geometry~\cite{Souza2000,Onishi2025}, and topology can constrain their
weight~\cite{Onishi2024}, but these relations do not specify its
spectral distribution. Projected flat-band
sum rules~\cite{MendezValderrama2024,Mao2025} constrain optical
integrals within a low-energy sector. Our multiband conductivity can
be integrated over the same window for comparison, with a consistent
treatment of the current and interactions. The upper moment $K$
additionally retains the polarizability of higher-energy transitions,
which enters the interband-zero condition. The SM
details this connection and the optical and geometric relations~\cite{SM}.

\emph{Finite doping.}---When the chemical potential enters a moir\'e
band, intraband charge motion supplies a finite Drude weight and $\chi(\omega)$ approaches $D$ at low frequency. The long-wavelength
branch then recovers $\omega_p\simeq\sqrt{\Lambda(q)D}$ and a double gate geometry gives an acoustic mode whereas the usual $\sqrt q$-dispersion is obtained without gates. At higher frequencies, the interband contribution changes $\chi(\omega)$ and bends the dispersion away from this Drude limit.

Figs.~\ref{fig:main}(d), (h) illustrate the two frequency regimes at $\mu\simeq150$~meV. The Fermi-surface weight
$D=30.6(e/\hbar)^2$~meV sets the long-wavelength response. Near the finite-frequency zero, Eq.~\eqref{eq:branch} instead follows the loss ridge approaching $\hbar\bar\omega=85.3$~meV.
The linear fit in this region has an intercept $\chi_0=130.7(e/\hbar)^2$~meV, which reflects the local slope
and fitted position of the zero, but is not the Fermi-surface Drude weight.

The Drude weight also enters the low-energy moment,
\begin{equation*}
 A=\frac{\pi D}{2}+\int_0^{W/\hbar}\sigma_1^{\rm reg}(\omega')\,d\omega'.
\end{equation*}
The moment estimate further depends on the distance from the candidate
zero, $\hbar\bar\omega_{\rm mom}$, to the upper absorption band. If the two are close, the frequency dependence of that absorption cannot be adequately represented by the static moment $K$ and we need to consider
\begin{equation*}
 K(\omega)=\mathcal P\int_{W/\hbar}^\infty
 \frac{\sigma_1^{\rm reg}(\omega')}{\omega'^2-\omega^2}\,d\omega'\;.
\end{equation*}
The balance between lower and upper optical weight thus becomes the
implicit equation $\bar\omega_{\rm mom}^2K(\bar\omega_{\rm mom})=A$. 

For the interband points in Fig.~\ref{fig:sumrule}(d), we first
determine $\bar\omega$ from the full reactive response,
$\chi(\bar\omega)=0$. We then evaluate $K(\bar\omega)$ and compare
$\sqrt{A/K(\bar\omega)}$ with $\bar\omega$. Their agreement tests
whether the lower optical weight can be represented by the single
moment $A$. To predict the zero from the absorption alone, one would
instead solve $\bar\omega_{\rm mom}^2K(\bar\omega_{\rm mom})=A$ without using the numerical zero as input.

\emph{Symmetry breaking.}---Symmetry breaking reorganizes the optical
weight even at a fixed reference filling. We compare the valley-polarized
(VP) and intervalley-coherent (IVC) Hartree--Fock states at $\nu=-2$
under pressure~\cite{Bultinck20,Sanchez24}. The calculations use
$\theta=3.5^\circ$ and enhanced interlayer hopping, with $\epsilon=20$
for VP and $\epsilon=15$ for IVC, where each state is energetically stable. Part of the optical contrast may thus reflect the different screening, but the static DOS and Drude weight show the same qualitative contrast at equal $\epsilon$~\cite{CompanionPRB}. At the reference chemical potential $\mu=0$,
both states are optically gapped, with onsets at $18.5$~meV for VP and
$53.3$~meV for IVC, see Fig.~\ref{fig:sb}(a).

The distinction extends beyond the absorption onset. IVC concentrates
optical weight in narrow lines, while the VP response is spread over a
broad continuum. Through the Kramers-Kronig relation, the peaked
IVC absorption produces a rapid variation of the reactive response and
the low-energy positive interval of $\chi$ in Fig.~\ref{fig:sb}(b).
The downward zero near $63$~meV has a slope of about $13.5\sigma_0$,
substantially larger than the slopes at the first neutral zeros of the
symmetric solutions. VP has no corresponding positive interval in this
low-energy range. Thus the optical spectra distinguish the two states
through both their dissipative and reactive response.

The IVC loss feature also evolves with chemical potential. At $\mu=0$
and $q=0.2$~nm$^{-1}$, the gated loss function peaks at $61.0$~meV with a
$5.3$~meV FWHM. At $\mu\simeq45$~meV, the peak remains near
$61$~meV while becoming narrower, so its sharpness
$Q_{\rm peak}=\omega_{\rm peak}/\Delta\omega_{\rm FWHM}$ rises from
$11.5$ to $36.5$, see Fig.~\ref{fig:sb}(f). These chemical-potential
sweeps change the occupations of the fixed Hartree-Fock bands. Pauli
blocking suppresses parts of the interband absorption and changes its
reactive background, thus reshaping the loss peak. For the peaks examined at $\mu=0$ and $\mu\simeq45$~meV, $\mathrm{Re}\,\varepsilon$ remains positive throughout $50<\hbar\omega<80$~meV. These are screened interband resonances and $Q_{\rm peak}$ measures their spectral sharpness, not a collective lifetime. Excitonic corrections beyond the RPA, not included here, may shift or sharpen this line. The companion paper compares the conductivity, dielectric function, and loss to show this evolution~\cite{CompanionPRB}.

The VP spectrum has no comparably sharp low-energy feature. The
combination of a higher absorption onset and a narrow interband resonance
in IVC therefore provides a distinctive optical signature which could help distinguish the two states.

Let us finally extend the moment analysis to the
symmetry-broken states, see Fig.~\ref{fig:sb}(d).
Here the separation energy is selected relative to the numerically
determined zero, so the comparison tests the moment description of an
already identified feature~\cite{SM}.
Despite the large variation of the slopes
in Fig.~\ref{fig:sb}(c), the static estimate
$\hbar\sqrt{A/K(0)}$ reproduces the energy scale of many VP and IVC
zeros. Among the 81 retained cases, the median absolute relative
error is $8.6\%$, with 46 cases within $10\%$. The agreement is
therefore less uniform than for the first neutral zero. This is because absorption
features close to a zero weaken the separation of scales underlying
the two-moment approximation, so the larger deviations require
retaining more of the frequency dependence of the optical response.

\emph{Summary.}---Interband transitions can sustain a finite-frequency
collective response in TBG even when the Fermi-surface Drude weight
vanishes. Downward zeros of the reactive response provide limiting energies for the resulting loss branches. Two absorption moments
estimate the first zero to about $10\%$ across the six neutral
datasets and relate its scale to energy-weighted interband quantum
geometry. At finite doping, the moment balance evaluated at the numerically determined zero remains consistent with many of the zero energies. Symmetry breaking produces further differences in the
absorption and loss spectra, i.e., the IVC state exhibits a narrow screened
interband resonance, while the VP response remains
broad in this energy range. This contrast offers an optical signature
of the ordered states beyond the size of their absorption gaps.

\emph{Data and code availability.}---All code used for raw data generation is openly available on Zenodo at \url{https://zenodo.org/records/17368106} \cite{Stauber25}.

\emph{AI disclosure.}---Codex (OpenAI) and Claude (Anthropic) assisted with drafting and editing, analytical checks, literature searches, and plotting code. The authors defined the scientific problem and approach, reviewed and edited the AI-assisted material, and take full responsibility for the manuscript, calculations, and references.

\emph{Acknowledgments.}---The work was supported by Ministerio de Ciencia, Innovación y Universidades (PID2023-146461NB-I00), CSIC Research Platform on Quantum Technologies (PTI-001), and Severo Ochoa program (CEX2024-001445-S). Access to computational resources of CESGA is gratefully acknowledged.

% =====================================================================
%  Supplemental Material
% =====================================================================
\onecolumngrid
\begin{center}
  \large\bfseries Supplemental Material
\end{center}
\twocolumngrid
\setcounter{section}{0}
\setcounter{subsection}{0}
\setcounter{equation}{0}
\setcounter{figure}{0}
\setcounter{table}{0}
\setcounter{secnumdepth}{2}
\renewcommand{\thesection}{S\Roman{section}}
\renewcommand{\theequation}{S\arabic{equation}}
\renewcommand{\thefigure}{S\arabic{figure}}
\renewcommand{\thetable}{S\arabic{table}}
\setlength{\emergencystretch}{1em}

\section{Model and interaction convention}
\label{sec:methods}
The atomistic Hamiltonian describes both the central moir\'e bands and the
remote bands that contribute to their exchange renormalization. Let
$\bm R$ label a moir\'e cell, $i$ an atomic site within it, and $s$ the
spin. The operator $c_{\bm R i s}$ annihilates an electron at
$\bm r_{\bm R i}=\bm R+\bm\delta_i$. We write
\begin{align}
 H&=H_0+H_V+H_U,\\
 H_0&=-\sum_{\bm R i,\bm R'j,s}
 t(\bm r_{\bm R i}-\bm r_{\bm R'j})
 c^\dagger_{\bm R i s}c_{\bm R'j s},\\
 H_V&=\frac12\sum_{\bm R i\ne\bm R'j}
 V_{\bm R i,\bm R'j}\,\delta n_{\bm R i}\delta n_{\bm R'j},\\
 H_U&=U\sum_{\bm R i}
 \delta n_{\bm R i\uparrow}\delta n_{\bm R i\downarrow}.
 \label{eq:atomisticH}
\end{align}
Following the interaction convention in Eq.~(S1) of
Ref.~\cite{SanchezSanchezRenorm2025}, densities are measured relative to
half filling:
\begin{equation*}
 \delta n_{\bm R i s}=c^\dagger_{\bm R i s}c_{\bm R i s}-\frac{n_0}{2}\;,\;
 \delta n_{\bm R i}=\sum_s\delta n_{\bm R i s}=n_{\bm R i}-n_0,
\end{equation*}
with $n_0=1$. Thus one electron per carbon site is the neutral reference, also when the state is doped. The density products in $H_V$ and $H_U$ involve distinct
spin orbitals, so their two-body parts already have the usual fermionic
normal-ordered form. The half-filling subtraction is written explicitly above and removes the neutral Hartree background
while retaining the off-site Fock exchange that renormalizes the hopping.
The on-site Coulomb matrix element is excluded from $H_V$ and represented
by $U$.

For the optical datasets considered here, the hopping follows the
Slater-Koster form~\cite{Moon13}. With $r=|\bm r|$ and
$r_z=\bm r\cdot\bm e_z$,
\begin{equation}
 t(\bm r)=t_\parallel e^{(a_0-r)/r_0}(1-r_z^2/r^2)+t_\perp e^{(d_\perp-r)/r_0}r_z^2/r^2\;.
 \label{eq:SKhopping}
\end{equation}
The parameters are $t_\parallel=2.7$~eV, $t_\perp=-0.48$~eV,
$a_0=1.42$~\AA, $d_\perp=3.34$~\AA, and $r_0=0.319a_0$.
The symmetric interacting calculations use $U=4$~eV at
$\epsilon_{\rm HF}=10$ and $U=9$~eV at $\epsilon_{\rm HF}=5$.
The bare case has no Hartree-Fock correction.

For distinct sites,
$V_{\bm R i,\bm R'j}=v(\bm r_{\bm R i}-\bm r_{\bm R'j})$,
with the double-gated potential~\cite{SanchezSanchezRenorm2025}
\begin{equation}
 v(\bm r)=\frac{e^2}{4\pi\varepsilon_0\epsilon_{\rm HF}}
 \sum_{p=-\infty}^{\infty}
 \frac{(-1)^p}{|\bm r+p\xi\bm e_z|}\;.
 \label{eq:imagepotential}
\end{equation}
The gate-to-gate distance is $\xi=10$~nm. The long-wavelength sheet
response treats the bilayer as lying halfway between the gates, giving
the Fourier-space kernel in Eq.~\eqref{eq:vgate}.

The self-consistent atomistic Hartree--Fock calculations follow
Refs.~\cite{SanchezSanchezStauber2026,SanchezSanchezRenorm2025}.
The symmetric solutions at $\theta=1.41^\circ$ and $1.08^\circ$ preserve
the crystal and valley symmetries at charge neutrality, $\nu=0$.
The valley-polarized (VP) and intervalley-coherent (IVC) inputs describe
pressure-induced magic-angle states at $\theta\simeq3.5^\circ$ and
$\nu=-2$, using enhanced interlayer hopping and $U=4$~eV~\cite{Sanchez24}.
They use $\epsilon_{\rm HF}=20$ for VP and $\epsilon_{\rm HF}=15$ for IVC;
$\mu=0$ denotes the corresponding reference insulating state. The chemical-potential dependence is calculated by varying the occupations of the reference Hartree-Fock bands, without repeating the self-consistency calculation.

The Hartree-Fock Hamiltonian determines both the transition energies
and the optical matrix elements. Keeping the remote bands includes their
exchange contribution before the optical response is calculated.
The subsequent dielectric response describes the induced electric field.
Changing its Coulomb kernel at fixed conductivity therefore changes the
screening of the response, while leaving the underlying Hartree-Fock
bands fixed. We distinguish the two screening parameters as
$\epsilon_{\rm HF}$ and $\epsilon_{\rm RPA}$.
For the symmetric spectra, $(\epsilon_{\rm HF},\epsilon_{\rm RPA})=(\infty,50),(10,10),(5,5)$. For the VP and IVC spectra these pairs are $(20,20)$ and $(15,15)$, respectively.

\section{Drude weight and electrostatic response}
The mean-field Hamiltonian $H_{\bm k}^{\rm MF}$ has cell-periodic
eigenstates $|u_{\bm k,n}\rangle$ and eigenenergies $\epsilon_{\bm k,n}$ with the velocity operator given by
$\hbar v_{\bm k}^{i}=\partial_{k_{i}}H_{\bm k}^{\rm MF}$.
The Fermi-surface Drude weight then is
\begin{equation}
 D_{ii}(\mu)=\frac{e^2g_s}{\mathcal A}\sum_{\bm k,n}
 |\langle u_{\bm k,n}|v_{\bm k}^{i}|u_{\bm k,n}\rangle|^2
 \partial_\mu f(\epsilon_{\bm k,n}-\mu)\;.
 \label{eq:Drude}
\end{equation}
Here $\mathcal A=N_cA_m$ is the sample area, with $N_c$ moir\'e cells
of area $A_m$, and $f$ is the Fermi function. The sum covers the first
moir\'e Brillouin zone and all bands. The factor $g_s=2$ accounts for
spin-degenerate bands.
For the scalar spectra we use the in-plane averages $D=(D_{xx}+D_{yy})/2$ and $\sigma=(\sigma_{xx}+\sigma_{yy})/2=\sigma_1+\mathrm{i}\sigma_2$. For the nematic VP state, a directional longitudinal response instead uses $\sigma_L=\hat q_i\sigma_{ij}\hat q_j$ and $D_L=\hat q_iD_{ij}\hat q_j$. The scalar loss calculated from the averaged conductivity is not, in general, the angular average of the directional loss.

The Kubo response and its Kramers-Kronig partner give
\begin{align}
 \sigma_1(\omega)&=\pi D\delta(\omega)+\sigma_1^{\rm reg}(\omega),\\
 \sigma_2(\omega)&=\frac{D}{\omega}
 +\frac{2\omega}{\pi}\mathcal P\int_0^\infty
 \frac{\sigma_1^{\rm reg}(\omega')}{\omega^2-\omega'^2}\,d\omega'.
 \label{eq:KKphysical}
\end{align}
Thus $D=\lim_{\omega\to0}\omega\sigma_2(\omega)$ and the
conductivity shall be given in units of $\sigma_0=e^2/(4\hbar)$.

For a sheet halfway between two grounded gates,
\begin{equation}
 V_{\rm g}(q)=\frac{e^2}{2\varepsilon_0\epsilon_{\rm RPA}q}G(q),
 \qquad G(q)=\tanh(q\xi/2)\;.
 \label{eq:vgate}
\end{equation}
Writing $\Lambda_{\rm g}(q)=q^2V_{\rm g}(q)/e^2$, the local dielectric
function and loss function are
\begin{equation}
 \varepsilon(q,\omega)=1+\frac{\mathrm{i}\Lambda_{\rm g}(q)\sigma(\omega)}{\omega},
 \qquad S(q,\omega)=-\mathrm{Im}\,\varepsilon^{-1}(q,\omega).
\end{equation}
The ungated kernel has $G=1$ and
$\Lambda_{\rm u}=q/(2\varepsilon_0\epsilon_{\rm RPA})$.
The companion manuscript compares both geometries~\cite{CompanionPRB}.

\section{Optical moments and finite-frequency zeros}
\label{sec:moments}
The reactive spectral weight $\chi(\omega)=\omega\sigma_2(\omega)$
has the limit $\chi(0)=D$. From Eq.~\eqref{eq:KKphysical},
\begin{equation}
 \chi(\omega)=D+\frac{2\omega^2}{\pi}\mathcal P\int_0^\infty
 \frac{\sigma_1^{\rm reg}(\omega')}{\omega^2-\omega'^2}\,d\omega'.
 \label{eq:exactbalance}
\end{equation}
At a zero $\bar\omega$, the Drude contribution and transitions below
$\bar\omega$ balance the negative contribution of transitions above it.
To approximate this balance, we divide the absorption at an energy $W$
between its lower and upper groups of transitions and define
\begin{align}
 A&=\frac{\pi D}{2}+\int_0^{W/\hbar}\sigma_1^{\rm reg}(\omega')\,d\omega'\;,\\
 K(\omega)&=\mathcal P\int_{W/\hbar}^\infty
 \frac{\sigma_1^{\rm reg}(\omega')}{\omega'^2-\omega^2}\,d\omega'\;.
 \label{eq:opticalmoments}
\end{align}
The moment $A$ is the low-energy optical spectral weight, including the
Drude contribution. The static upper moment $K(0)$ measures the
polarizability of the higher-energy transitions; their contribution to
the sheet polarizability is $2K(0)/\pi$, as derived below.
When most of the lower optical weight lies well below the frequency
of interest, its denominator can be replaced by $\omega^2$, giving
\begin{equation}
 \chi(\omega)\simeq\frac2\pi[A-\omega^2K(\omega)].
 \label{eq:momentresponse}
\end{equation}
If the upper transitions are also sufficiently far above this frequency,
$K(\omega)\simeq K(0)$ and
$\bar\omega_{\rm mom}=\sqrt{A/K(0)}$. The approximation depends on the
positions and weights of the absorption bands; a minimum between them
alone does not ensure its accuracy.

For frequency-dependent $K$, let $\bar\omega_{\rm mom}$ instead denote a root of $\bar\omega_{\rm mom}^2K(\bar\omega_{\rm mom})=A$. The slope at this root is
\begin{equation}
 \bar\sigma_{\rm mom}=\frac4\pi\bar\omega_{\rm mom}K(\bar\omega_{\rm mom})
 +\frac2\pi\bar\omega_{\rm mom}^2K'(\bar\omega_{\rm mom}).
 \label{eq:dynamicslope}
\end{equation}
For nearly constant $K$, this reduces to
$\bar\sigma_{\rm mom}=4\sqrt{AK(0)}/\pi$.
The static estimate and the frequency-dependent check in the main
paper are distinct: the latter evaluates $K(\bar\omega)$ at a zero
already obtained from the full reactive response. It tests the moment
balance at that frequency. An independent frequency-dependent estimate
would instead solve $\bar\omega_{\rm mom}^2K(\bar\omega_{\rm mom})=A$.

% The compact schematic is embedded here; no separate image is required.
\begin{figure*}[!t]
\centering
\begin{tikzpicture}[font=\fontsize{9}{11}\selectfont,line width=0.55pt]
\definecolor{lcblue}{RGB}{0,92,170}
\definecolor{lcteal}{RGB}{0,125,120}
\definecolor{lcorange}{RGB}{210,91,0}
\begin{scope}[x=0.94cm,y=0.75cm]
\def\lcabsorption{(0,0.10)
 .. controls (0.50,0.18) and (0.80,0.65) .. (1.18,2.25)
 .. controls (1.33,2.88) and (1.55,1.27) .. (1.91,0.78)
 .. controls (2.40,0.33) and (3.15,0.21) .. (4.10,0.18)
 .. controls (5.00,0.18) and (5.75,0.47) .. (6.28,1.30)
 .. controls (6.83,2.10) and (7.07,2.92) .. (7.60,2.75)
 .. controls (8.09,2.59) and (8.37,1.44) .. (9.20,1.08)}
% Shading identifies the integration sectors, not the value of K.
\begin{scope}
\clip (0,0) rectangle (3.05,3.25);
\fill[lcteal!19] \lcabsorption -- (9.20,0) -- cycle;
\end{scope}
\begin{scope}
\clip (3.05,0) rectangle (9.20,3.25);
\fill[lcorange!17] \lcabsorption -- (9.20,0) -- cycle;
\end{scope}
\draw[gray,densely dashed,line width=0.4pt] (3.05,0) -- (3.05,3.15);
\node[above] at (3.05,3.15) {$W/\hbar$};
\draw[black!60,line width=0.4pt] (0,-1.25) -- (0,3.35);
\draw[black!45,line width=0.4pt] (0,0) -- (9.35,0);
\node[left] at (0,0) {$0$};
\draw[black,line width=0.7pt] \lcabsorption;
\draw[black,dashed,line width=0.65pt]
 (0,1.50) .. controls (0.15,0.52) and (0.27,0.17) .. (0.72,0.06)
 .. controls (1.12,0.01) and (2.30,0) .. (9.20,0);
\draw[lcblue,line width=0.85pt]
 (0,0) .. controls (0.07,0.48) and (0.18,0.69) .. (0.33,0.44)
 .. controls (0.58,0.02) and (0.84,-0.83) .. (1.04,-0.67)
 .. controls (1.24,-0.52) and (1.33,1.16) .. (1.69,1.03)
 .. controls (2.30,0.82) and (3.12,0.20) .. (4.12,0)
 .. controls (4.96,-0.15) and (5.78,-1.02) .. (6.39,-0.98)
 .. controls (7.02,-0.94) and (7.30,1.39) .. (8.10,1.56)
 .. controls (8.48,1.64) and (8.91,1.47) .. (9.20,1.39);
\fill[lcblue] (4.12,0) circle[radius=1.5pt];
\draw[lcblue,line width=0.45pt] (4.12,-0.10) -- (4.12,-0.64);
\node[lcblue,below] at (4.12,-0.64) {$\bar\omega$};
\node[lcteal,font=\fontsize{11}{12}\selectfont] at (1.37,1.15) {$A$};
\node[lcorange,font=\fontsize{11}{12}\selectfont] at (7.30,1.30) {$K$};
\node at (4.60,-1.70) {Frequency $\omega$ (arb. units)};
\node[rotate=90] at (-0.75,1.05) {Conductivity (arb. units)};
\node[anchor=west,font=\bfseries] at (-0.10,3.85) {(a)};
\draw[dashed,line width=0.65pt] (0.72,3.85) -- (1.25,3.85);
\node[anchor=west,font=\fontsize{8}{10}\selectfont] at (1.32,3.85) {Intraband $\sigma_1$};
\draw[line width=0.7pt] (3.66,3.85) -- (4.19,3.85);
\node[anchor=west,font=\fontsize{8}{10}\selectfont] at (4.26,3.85) {Interband $\sigma_1$};
\draw[lcblue,line width=0.85pt] (6.80,3.85) -- (7.33,3.85);
\node[anchor=west,font=\fontsize{8}{10}\selectfont] at (7.40,3.85) {Total $\sigma_2$};
\end{scope}
\begin{scope}[xshift=10.10cm,y=0.75cm]
\node[anchor=west,font=\bfseries] at (0,3.85) {(b)};
% Parallel branches, with the same voltage across L and C.
\draw (1.00,0.85) -- (1.00,1.12);
\draw (1.00,2.30) -- (1.00,2.85) -- (4.45,2.85) -- (4.45,1.93);
\draw (4.45,1.63) -- (4.45,0.85) -- (1.00,0.85);
\draw[lcteal,line width=0.8pt]
 (1.00,1.12)
 .. controls (0.60,1.12) and (0.60,1.415) .. (1.00,1.415)
 .. controls (0.60,1.415) and (0.60,1.710) .. (1.00,1.710)
 .. controls (0.60,1.710) and (0.60,2.005) .. (1.00,2.005)
 .. controls (0.60,2.005) and (0.60,2.300) .. (1.00,2.300);
\draw[lcorange,line width=0.8pt] (4.02,1.93) -- (4.88,1.93);
\draw[lcorange,line width=0.8pt] (4.02,1.63) -- (4.88,1.63);
\draw (2.72,2.85) -- (2.72,3.30);
\draw (2.72,0.85) -- (2.72,0.40);
\draw[fill=white] (2.72,3.34) circle[radius=1.7pt];
\draw[fill=white] (2.72,0.36) circle[radius=1.7pt];
\fill (2.72,2.85) circle[radius=0.9pt];
\fill (2.72,0.85) circle[radius=0.9pt];
\node[lcteal] at (1.43,1.74) {$L$};
\node[lcorange] at (3.65,1.78) {$C$};
\node[lcteal] at (1.04,-0.21) {$L^{-1}=2A/\pi$};
\node[lcorange] at (4.15,-0.21) {$C=2K(0)/\pi$};
\node at (2.72,-1.23) {$\displaystyle\bar\omega_{\rm mom}=\frac{1}{\sqrt{LC}}=\sqrt{\frac{A}{K(0)}}$};
\end{scope}
\end{tikzpicture}
\caption{Schematic connection between (a) optical absorption and
(b) the parallel LC response. Shading identifies the low- and
high-energy integration sectors, separated at $W/\hbar$.
The upper moment $K(0)$ includes the weight $1/\omega'^2$ and is
not the unweighted orange area. The dashed intraband peak is absent
at charge neutrality and zero temperature, where interband transitions
alone supply $A$. The blue zero marks reactive-current cancellation,
approximated by $\bar\omega_{\rm mom}=1/\sqrt{LC}$; a finite-$q$
dielectric zero also involves $C_{\rm env}$ in
Eq.~\eqref{eq:lccoulomb}. The curves illustrate separated absorption
groups and are not a fit to a calculated TBG spectrum.}
\label{fig:lc}
\end{figure*}
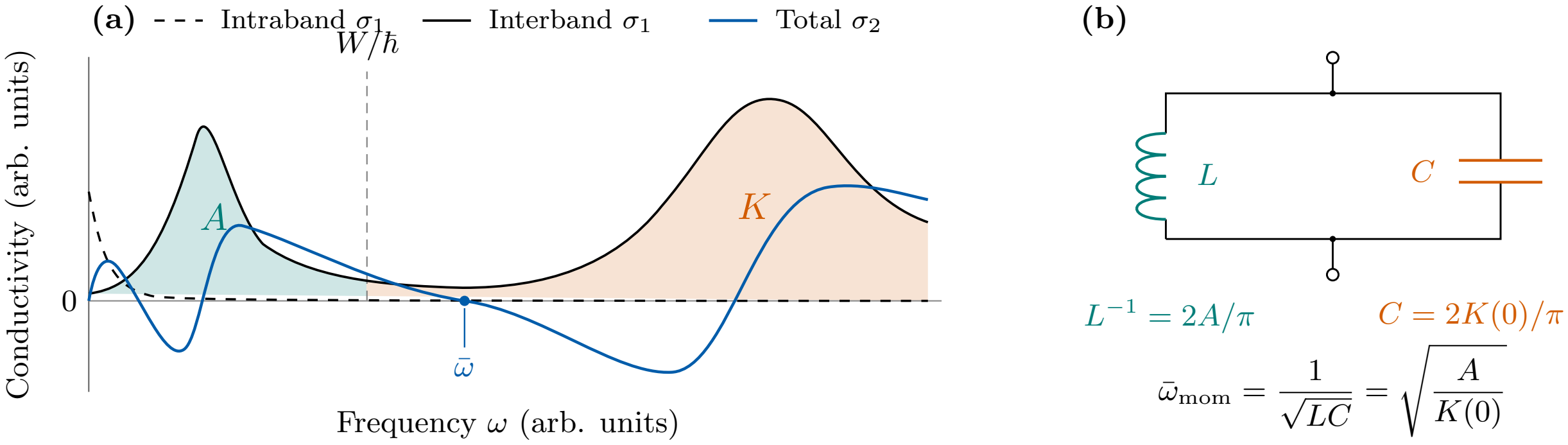

\emph{Relation to polarizability.}---The physical meaning of $K(0)$
follows from the relation between current and polarization. Consider the causal conductivity $\sigma_>$ associated
with absorption above $W/\hbar$, without a Drude term. Below this
absorption threshold, Eq.~\eqref{eq:KKphysical} gives
\begin{equation}
 \sigma_>(\omega)=-\frac{2\mathrm{i}\omega}{\pi}K(\omega).
 \label{eq:upperconductivity}
\end{equation}
For a sheet polarization $P_>$ driven by the local in-plane electric field
$E_\parallel$, $j_>=\partial_tP_>=-\mathrm{i}\omega P_>$.
Since $j_>=\sigma_>E_\parallel$, the static sheet polarizability
contributed by these transitions is
\begin{equation}
 \lim_{\omega\to0}\frac{P_>(\omega)}{E_\parallel(\omega)}
 =\frac{2}{\pi}K(0)
 =\frac{2}{\pi}\int_{W/\hbar}^{\infty}
 \frac{\sigma_1^{\rm reg}(\omega')}{\omega'^2}\,d\omega'.
 \label{eq:upperpolarizability}
\end{equation}
A slowly varying field admixes higher-energy states into the occupied
states and displaces charge without creating real interband excitations.
This virtual response is finite even though absorption from these
transitions vanishes at low frequency. Its contribution to $\sigma_2$
is negative, producing the $-\omega^2K$ term in
Eq.~\eqref{eq:momentresponse}. It can balance the positive response of
the lower transitions even when $D=0$. The inverse-square frequency
weight is fixed by the Kramers-Kronig relation and $j=\partial_tP$.

\emph{Parallel LC interpretation.}---When the probe frequency lies well
above the lower transitions and well below the upper ones, the two
moments have a simple circuit interpretation, illustrated in
Fig.~\ref{fig:lc}. With the time dependence $e^{-\mathrm{i}\omega t}$,
the reactive sheet admittance is
\begin{equation}
 \mathrm{i}\sigma_2(\omega)\simeq
 \frac{2\mathrm{i}A}{\pi\omega}-\frac{2\mathrm{i}\omega K(0)}{\pi}
 =\frac{\mathrm{i}}{\omega L}-\mathrm{i}\omega C,
 \label{eq:lcadmittance}
\end{equation}
where
\begin{equation}
 L=\frac{\pi}{2A},\qquad C=\frac{2K(0)}{\pi}.
 \label{eq:lcparameters}
\end{equation}
Here $L$ and $C$ are effective circuit parameters for the sheet
admittance, with units of henry and farad, respectively; $C$ is a sheet
polarizability, rather than a capacitance per unit area.

The lower transitions are probed on their high-frequency side, where
their reactive current lags the electric field by a quarter cycle.
They therefore supply an inductive response even if all their optical
weight is interband. The upper transitions are probed below their
excitation energies: they polarize virtually, and the polarization
current leads the field by a quarter cycle, giving the capacitive term
in Eq.~\eqref{eq:lcadmittance}. The two contributions add in parallel
because both respond to the same local field. At charge neutrality,
$D=0$ does not imply $A=0$, so no Fermi-surface Drude weight is needed
for this finite-frequency inductive response. At finite doping,
$L^{-1}=D+2A^{\rm reg}/\pi$ also includes the true Drude weight.

The parallel resonance is the cancellation of the two reactive
currents. Its frequency and reactive-weight slope are
\begin{equation}
 \bar\omega_{\rm mom}=\frac{1}{\sqrt{LC}},\qquad
 \bar\sigma_{\rm mom}=2\sqrt{\frac{C}{L}}=\frac{2}{Z_{\rm LC}},
 \label{eq:lczeroslope}
\end{equation}
with $Z_{\rm LC}=\sqrt{L/C}$. This identifies the optical zero and
explains why its position depends on $A/K(0)$ while its slope depends
on $AK(0)$. Absorption can remain finite at the cancellation frequency;
the circuit interpretation alone therefore does not establish a sharp
loss peak. If $K(\omega)$ varies appreciably, the capacitance becomes
frequency dependent, $C(\omega)=2K(\omega)/\pi$, and the derivative term
in Eq.~\eqref{eq:dynamicslope} must be retained.

The Coulomb field enters through the dielectric condition
$\omega_p^2=\Lambda_{\rm g}(q)\chi(\omega_p)$. Substituting the static
moment response gives
\begin{equation}
 \omega_p^2(q)\simeq\frac{1}{L[C+C_{\rm env}(q)]},\qquad
 C_{\rm env}(q)=\frac{1}{\Lambda_{\rm g}(q)}.
 \label{eq:lccoulomb}
\end{equation}
Thus the electrostatic kernel adds a mode-dependent capacitance in
this circuit representation. It depends on $q$ and the gate geometry,
and is distinct from the intrinsic interband contribution $C$.
At fixed optical input, changing the gates changes $C_{\rm env}$,
while $L$ and $C$ remain fixed. Increasing $\Lambda_{\rm g}$ brings the
collective frequency towards the optical zero from below. This
expression applies only when its root lies within the frequency
window of the moment approximation and the local response remains
valid. In particular, extrapolating Eq.~\eqref{eq:lcadmittance} to
$\omega=0$ would incorrectly assign a Drude weight $1/L$ to the
neutral system.

\emph{Choice of separation energy $W$.}---For the neutral symmetric
spectra, $W$ is the minimum of the smoothed absorption between the
low-energy plateau and the first flat-to-remote-band feature. This
choice uses the absorption alone. For the first neutral zero, the plateau extends above $\bar\omega$, so the separation of scales is only partial and the agreement shown in Fig.~2(b) of the main paper is empirical. Doped interband cases retain the
neutral value for the same angle and screening. The green,
Drude-dominated cases in Fig.~2 of the main paper instead use the upper edge of the
widest interval below the known zero with $\sigma_1<0.02\sigma_0$,
width at least 5~meV, and $W>\hbar\bar\omega/2$.
For the symmetry-broken spectra, the low-absorption class defined below
uses the upper edge of the widest interval below the zero with
$\sigma_1<0.02\sigma_0$ and a minimum width of 3~meV. The other cases use the minimum of the
smoothed absorption within 60~meV above the zero. Thus the neutral cut
is independent of the zero, whereas the Drude-dominated and
symmetry-broken cuts use its known position. 

\emph{Numerical comparisons and symbols.}---Figure~2(c),(d) of the main
paper uses the first retained downward zero of each spectrum. Blue and
red identify the interband construction at $1.41^\circ$ and $1.08^\circ$;
green identifies the Pauli-blocked, Drude-dominated construction. Circles
and squares distinguish the angles. 
When the upper integral contains only transitions above $\bar\omega$,
$K(\bar\omega)\ge K(0)$. Three cases fail this check and are omitted
from Fig.~2(d). The symmetry-broken comparison in Fig.~3(d) retains
81 cases with positive $K(0)$ and $K(\bar\omega)$.

Filled circles and squares in Fig.~3(c)--(e) identify low absorption
immediately below an optical zero. We require the mean $\sigma_1$ over
$0.9\bar\omega<\omega<\bar\omega$ to be below $0.1\sigma_0$, together
with an interval of width at least 3~meV below $\hbar\bar\omega$ in which
$\sigma_1<0.02\sigma_0$. This gives 25 filled and 56 open symbols.
The legend labels these classes \emph{Low absorption} and
\emph{High absorption}; the latter means that at least one of the two low-absorption
conditions fails. This classification does not determine
the width of a finite-$q$ loss peak.
The matching crosses in Fig.~3(e),(f) instead show the energies and
$Q_{\rm peak}=\omega_{\rm peak}/\Delta\omega_{\rm FWHM}$ of the same
gated loss peaks at $q=0.2$~nm$^{-1}$ and the same chemical potentials.
Crosses are shown at selected chemical potentials for legibility; the
curves contain all retained resolved-width cases. Peaks are selected only
in the interval 50-80~meV, and three VP cases without both half-maximum crossings
are omitted. 

\begin{figure*}[!tbp]\centering
\includegraphics[width=.98\textwidth]{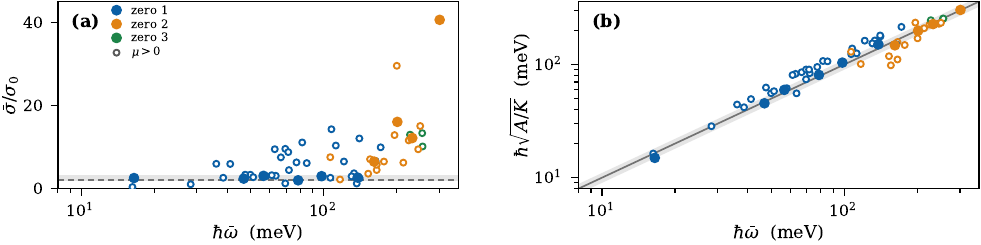}
\caption{Moment comparison for successive optical zeros. Colors label
the first (blue), second (orange), and third (green) zero, unlike the
construction/angle colors in Fig.~2 of the main paper. Filled symbols
are neutral spectra ($\mu=0$); open symbols are doped spectra ($\mu>0$),
without an absorption or linewidth classification. (a) Slopes at the
zeros; the shaded $2$--$3.1\,\sigma_0$ range refers to the first neutral
zero. (b) Static estimate $\hbar\sqrt{A/K(0)}$ against the reference zero
energy; the diagonal band marks $\pm10\%$.}
\label{fig:appzeros}
\end{figure*}

Fig.~\ref{fig:appzeros} extends the static moment comparison to higher
zeros. Their slopes vary more widely than at the first neutral zero,
because nearby absorption produces a more rapidly varying reactive
response. Many estimated energies follow the diagonal, but the spread
precludes treating the shaded 10\% interval as a general error bound.
The reference is always the zero of the full reactive response.

\section{Quantum geometry and the interband optical weight}
\label{sec:geometry}
The following relations specify the geometric content of the optical input.
They apply to an independent-particle Bloch Hamiltonian, including a
Hartree-Fock Hamiltonian when its velocity operator is treated consistently.

For an isolated band $n$, let $|u_{\bm k,n}\rangle$ be the normalized
cell-periodic eigenstate of the Bloch Hamiltonian $H_{\bm k}$ with energy
$\epsilon_{\bm k,n}$. We define~\cite{Provost1980}
\begin{align}
 \mathcal Q^n_{ij}(\bm k)
 &=\langle\partial_{i} u_{\bm k,n}|[1-P_n(\bm k)]
 |\partial_{j} u_{\bm k,n}\rangle\nonumber\\
 &=g^n_{ij}(\bm k)-\tfrac{\mathrm{i}}{2}\Omega^n_{ij}(\bm k),\\
 P_n(\bm k)&=|u_{\bm k,n}\rangle\langle u_{\bm k,n}|,\\
 r^{i}_{nm}(\bm k)&=\mathrm{i}\langle u_{\bm k,n}|\partial_{i} u_{\bm k,m}\rangle,
 \qquad n\ne m.
\end{align}
Here $i,j=x,y$ and $\partial_{i}\equiv\partial/\partial k_{i}$. With this
Berry-curvature convention,
$\Omega^n_{ij}(\bm k)=-2\,\mathrm{Im}\,\mathcal Q^n_{ij}(\bm k)$.
Completeness gives
$g^n_{ii}(\bm k)=\sum_{m\ne n}|r^{i}_{nm}(\bm k)|^2$ and we further have
\begin{equation}
 |v^{i}_{nm}(\bm k)|^2=
 \frac{\Delta_{mn}^2(\bm k)}{\hbar^2}|r^{i}_{nm}(\bm k)|^2,
 \label{eq:geomvelocity}
\end{equation}
where $\Delta_{mn}(\bm k)=\epsilon_{\bm k,m}-\epsilon_{\bm k,n}$ and
$v^{i}_{nm}(\bm k)=\langle u_{\bm k,n}|v^{i}_{\bm k}|u_{\bm k,m}\rangle$ with 
$\hbar v^{i}_{\bm k}=\partial_{k_{i}}H_{\bm k}$.

At positive frequency the longitudinal interband conductivity is
\begin{equation}
 \begin{split}
 \sigma^{\rm reg}_{1,ii}(\omega)&=\frac{\pi e^2}{\hbar}\frac{g_s}{\mathcal A}\sum_{\bm k} \sum_{\substack{n,m\\\Delta_{mn}(\bm k)>0}}(f_{\bm k,n}-f_{\bm k,m})\\
 &\quad\times\Delta_{mn}(\bm k)|r^{i}_{nm}(\bm k)|^2\delta[\hbar\omega-\Delta_{mn}(\bm k)].
 \end{split}\label{eq:geomoptical}
\end{equation}
Here $f_{\bm k,n}=f(\epsilon_{\bm k,n}-\mu)$ is the Fermi occupation and we use the same notation as in Eq.~\eqref{eq:Drude}. 
Eq.~\eqref{eq:geomoptical} makes the distinction
between a joint density of states and an absorption spectrum explicit, see also~\cite{Topp2021,Chen2025}.

\subsection{The two moments and the inverse-first optical sum}
The regular low-energy moment and the static upper moment are
\begin{align}
 A_{ii}^{\rm reg}(W)
 &=\frac{\pi e^2}{\hbar^2}\frac{g_s}{\mathcal A}\sum_{\bm k}
 \sum_{\substack{n,m\\0<\Delta_{mn}(\bm k)<W}}
 (f_{\bm k,n}-f_{\bm k,m})\nonumber\\
 &\qquad\times\Delta_{mn}(\bm k)|r^{i}_{nm}(\bm k)|^2\;,\label{eq:geomA}\\
 K_{ii}(0;W)
 &=\pi e^2\frac{g_s}{\mathcal A}\sum_{\bm k}
 \sum_{\substack{n,m\\\Delta_{mn}(\bm k)>W}}
 (f_{\bm k,n}-f_{\bm k,m})\nonumber\\
 &\qquad\times\frac{|r^{i}_{nm}(\bm k)|^2}{\Delta_{mn}(\bm k)}\;.
 \label{eq:geomK}
\end{align}
Here, $W$ is the energy used in Eq.~\eqref{eq:opticalmoments} and at finite $\mu$, the Drude weight contribution is included as $A_{ii}=A_{ii}^{\rm reg}+\pi D_{ii}/2$. Thus $A$ and $K$ are different energy-weighted
sums of pair-resolved metric contributions. In particular, $K(0)$ weights the squared interband dipole matrix
 element by the inverse transition energy. Multiplication by $2/\pi$
 gives the usual static dipole polarizability, as in
 Eq.~\eqref{eq:upperpolarizability}. The ratio $A/K(0)$ cannot in general
 be inferred from a topological invariant or from band energies alone.

The LC parameters in Eq.~\eqref{eq:lcparameters} make these two
geometric weightings directly visible. For a chosen direction $i$,
$L_i^{-1}=2A_{ii}/\pi$ and $C_i=2K_{ii}(0;W)/\pi$, with no sum over
$i$. At $D=0$ and zero temperature, Eqs.~\eqref{eq:geomA} and  \eqref{eq:geomK} give
\begin{equation}
 \hbar\bar\omega_{{\rm mom},i}=
 \left[
 \frac{\displaystyle\sum_{\bm k,n\in{\rm occ},m\in{\rm unocc}}^{\Delta_{mn}<W}
 \Delta_{mn}(\bm k)|r^i_{nm}(\bm k)|^2}
 {\displaystyle\sum_{\bm k,n\in{\rm occ},m\in{\rm unocc}}^{\Delta_{mn}>W}
 |r^i_{nm}(\bm k)|^2/\Delta_{mn}(\bm k)}
 \right]^{1/2}.
 \label{eq:lcgeometry}
\end{equation}
For the scalar spectra, the same relation uses
$(|r^x_{nm}|^2+|r^y_{nm}|^2)/2$ in both sums. Low-energy interband
transitions contribute to the inverse inductance with an energy
weight, while upper transitions contribute to the capacitance with an
inverse-energy weight. The latter is the restricted contribution to
the intrinsic interband capacitance discussed in
Ref.~\cite{Komissarov2024}; the relation of these weightings to optical
moments is developed in Ref.~\cite{VermaQueiroz2025}. Both circuit
parameters therefore carry quantum-geometric information, but their
values also require the transition energies and occupations. A total
quantum metric or a topological invariant alone cannot predict the
zero. 

For a band insulator at zero temperature, a different moment removes
this energy weight:
\begin{equation}
 \begin{split}
 \frac{\hbar}{\pi e^2}\int_0^\infty\frac{\sigma^{\rm reg}_{1,ii}(\omega)}{\omega}\,d\omega
 &=\frac{g_s}{\mathcal A}\sum_{\bm k} \sum_{\substack{n\in\mathrm{occ}\\m\in\mathrm{unocc}}}|r^{i}_{nm}(\bm k)|^2\\
 &=\frac{g_s}{\mathcal A}\sum_{\bm k} g^{\rm occ}_{ii}(\bm k)\;.
 \end{split}
 \label{eq:metricmoment}
\end{equation}
Here $g^{\rm occ}_{ii}$ is the metric of the occupied subspace,
with transitions restricted to unoccupied bands as shown in the first
line. This is the optical-localization relation discussed by Souza, Wilkens,
and Martin~\cite{Souza2000}. Related many-body optical and density sum rules
are formulated in terms of quantum weight by Onishi and
Fu~\cite{Onishi2025}. 

% Queue the comparison figure early so it precedes the references.
\begin{figure*}[!t]\centering
\includegraphics[width=0.99\textwidth]{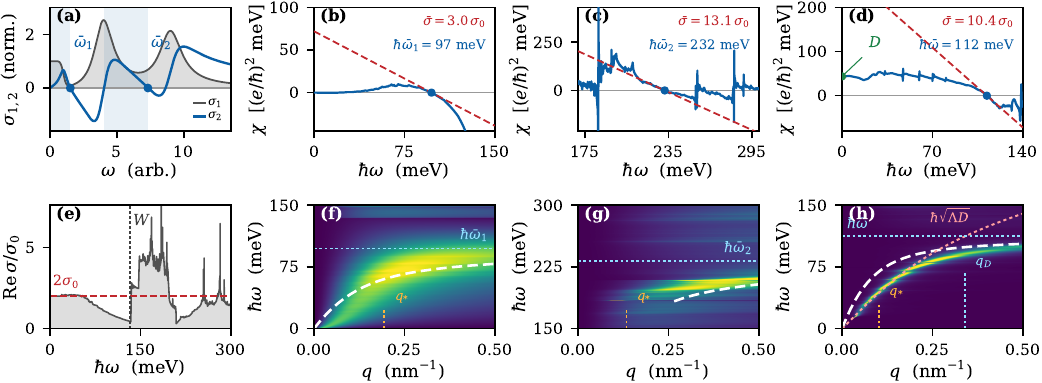}
\caption{Optical conductivity and loss function for $\theta=1.41^\circ$, $\epsilon=10$, and double-gate geometry with $\xi=10$~nm.
 (a) Schematic absorption and reactive response where shading marks $\sigma_2>0$.
 (e) $\sigma_1(\omega)$ in units of $\sigma_0=e^2/4\hbar$ at $\mu=0$.
 (b),(c) Downward zeros of $\chi$ with linear fits (red).
 (f),(g) Loss maps with Eq.~(4) of the main text (white) and $\hbar\bar\omega$ (dotted).
 (d),(h) The same construction at $\mu\simeq150$~meV, including the Drude
 curve $\omega_D=\sqrt{\Lambda(q)D}$ with $D=44(e/\hbar)^2$~meV.
 Orange ticks mark $\Lambda(q_*)\bar\sigma=\bar\omega$ in (f)--(h); the violet tick in (h) marks $\Lambda(q_D)D=\bar\omega^2$.}
\label{fig:141}
\end{figure*}

\emph{Comparison with projected flat-band sum rules.}
A multiband calculation can be compared with a projected theory by
integrating the conductivity over the same low-energy window.
For a controlled reduction to isolated active bands, agreement requires
a consistent effective Hamiltonian and electromagnetic operators:
projection changes the current and diamagnetic response as well as
the interactions~\cite{MendezValderrama2024,Mao2025}.

The two projected sums considered in these works have different
frequency weights. In our angular-frequency convention, define
\begin{align}
 \mathcal I_0(\omega_c)&=\frac{\pi D}{2}
 +\int_0^{\omega_c}\sigma_1^{\rm reg}(\omega)\,d\omega,\\
 \mathcal I_{-1}(\omega_c)&=\int_0^{\omega_c}
 \frac{\sigma_1^{\rm reg}(\omega)}{\omega}\,d\omega.
 \label{eq:partialsums}
\end{align}
The cutoff $\omega_c$ must delimit the low-energy transitions described
by the effective theory. Mendez-Valderrama, Mao, and
Chowdhury~\cite{MendezValderrama2024} relate the unweighted partial sum
to the effective diamagnetic response. Our $A=\mathcal I_0(W/\hbar)$
is the corresponding optical integral when $W$ selects the same sector.
The selection of $W$ for the moment comparison does not, by itself,
identify that projected sector.

For insulating states, where $D=0$, the inverse-frequency partial sum
$\mathcal I_{-1}$ is the quantity studied by Mao
\emph{et al.}~\cite{Mao2025}. It can also be evaluated from our
multiband conductivity. In their interacting Slater-determinant
insulators, it is related to a projected many-body quantum geometry;
for more general correlated states, the excitation spectrum also
matters. In our band description, extending the integral to all
frequencies gives Eq.~\eqref{eq:metricmoment}.

The upper moment $K(0)$ contains additional information: the
inverse-square-weighted absorption of higher-energy transitions.
These transitions contribute to the polarizability and the
finite-frequency zero even when they lie outside the projected
optical window. Retaining them allows us to examine both the
low-energy partial sums and the response involving remote bands.

The extent of the band space and the treatment of correlations are
separate issues. Our optical input is the independent-particle
response of a self-consistent Hartree--Fock Hamiltonian; a quantitative
comparison with an interacting projected sum rule must also match
the state and the approximation for its optical response. For example,
the chiral flat-band limit studied in
Ref.~\cite{MendezValderrama2024} has finite interaction-induced
single-particle dispersion but vanishing low-energy optical weight at
integer fillings. The latter therefore cannot be inferred from the
bandwidth alone. Our estimates of $\bar\omega_{\rm mom}$ and
$\bar\sigma_{\rm mom}$ are approximations to the Kramers-Kronig balance,
not exact optical sum rules.

\emph{Relation to topology.}
Positivity of the quantum geometric tensor implies, in two dimensions,
$g^n_{xx}(\bm k)+g^n_{yy}(\bm k)\ge|\Omega^n_{xy}(\bm k)|$ for an isolated band. For the occupied
subspace the analogous trace inequality gives
\begin{equation}
 \int_{\rm BZ}d^2k\,\mathrm{tr}\,g^{\rm occ}(\bm k)
 \ge 2\pi|\mathcal C|,
 \label{eq:chernbound}
\end{equation}
Here $\mathcal C$ is the Chern number of the same occupied subspace,
per spin when $g_s$ is written separately. Together with
Eq.~\eqref{eq:metricmoment}, this constrains integrated longitudinal
optical weight~\cite{Onishi2024}. It is not a lower bound on the height or
quality factor of an individual plasmon peak. The optical weight can be
spread over a broad continuum, placed at high energy, or accompanied by
strong absorption at the candidate mode frequency.

A zero Chern number, or even vanishing Berry curvature away from band
degeneracies, does not imply a vanishing quantum metric. Conversely,
finite Berry curvature need not produce a sharp longitudinal mode. The fragile and Euler-class topology of suitable TBG band subspaces is a
precise, symmetry-dependent notion~\cite{Ahn2019}. We do not assign such
an invariant to the present Hartree--Fock states from their absorption
spectra. 

% Added comparison with the former main-text Figure 1.
\section{Optical response at $\theta=1.41^\circ$}
\label{sec:dielectric141}
Figure~\ref{fig:141} shows the $\theta=1.41^\circ$ counterpart of Fig.~1
of the main text, with the same screening and gate geometry.
The downward zeros of $\chi$ provide reference energies for the
linear branch approximation. However, an optical zero cannot itself be a
dielectric zero as $\chi(\bar\omega)=0$ gives $\mathrm{Re}\,\varepsilon(q,\bar\omega)=1$. A finite-$q$ crossing instead requires enough positive reactive weight below this energy to satisfy $\Lambda_{\rm g}(q)\chi(\omega)=\omega^2$.

For the neutral low-energy feature in panel (f), the loss function
has a broad maximum near $88$~meV at $q=0.4$~nm$^{-1}$.
Nevertheless, $\mathrm{Re}\,\varepsilon$ remains positive throughout
$10<\hbar\omega<140$~meV, with a minimum of about $0.175$.
This contrasts with the neutral $1.08^\circ$ response in
Fig.~1(f) of the main text, where $\mathrm{Re}\,\varepsilon=0$
near $\hbar\omega=38$~meV at the same momentum. In contrast, the higher branch in panel (g) has a $\mathrm{Re}\,\varepsilon=0$ crossing, near $202$~meV at $q=0.4$~nm$^{-1}$, and thus corresponds to a damped plasmon also at $\theta=1.41^\circ$.

% Shared bibliography for the main text and Supplemental Material.

% Supplement-only reference Ahn2019 is cited in the SM entry below.
% Slightly tighter reference leading avoids a nearly empty final page.
%

\end{document}